\documentclass[sigconf,nonacm]{acmart}

\usepackage{booktabs}
\usepackage{tabularx}
\usepackage{xspace}
\graphicspath{{figures/}}
\newcommand{\sysname}{TraceAssist\xspace}
\newcommand{\rqanswer}[2]{\par\smallskip\noindent\fbox{\parbox{\dimexpr\columnwidth-2\fboxsep-2\fboxrule\relax}{\small\textbf{Answer to RQ#1.} #2}}\par\smallskip}
\newcommand{\bench}{TraceSymptoms\xspace}

\title[Let Code Measure, Let the LLM Explain]{Let Code Measure, Let the LLM Explain: Answering Kernel Trace Questions with TraceAssist}
\subtitle{Industrial Paper}

\author{Sneh Patel}
\affiliation{\institution{Brock University}\city{St.\ Catharines}\state{Ontario}\country{Canada}}
\email{sp18oo@brocku.ca}

\author{Yuvraj Sehgal}
\affiliation{\institution{Brock University}\city{St.\ Catharines}\state{Ontario}\country{Canada}}
\email{ys19rk@brocku.ca}

\author{Mahsa Panahandeh}
\orcid{0000-0002-6369-8982}
\affiliation{\institution{University of Ottawa}\city{Ottawa}\state{Ontario}\country{Canada}}
\email{mpanahan@uottawa.ca}

\author{Francois Tetreault}
\affiliation{\institution{Ciena Corporation}\city{Ottawa}\state{Ontario}\country{Canada}}
\email{ftetreau@ciena.com}

\author{Naser Ezzati-Jivan}
\orcid{0000-0003-1435-6297}
\affiliation{\institution{Brock University}\city{St.\ Catharines}\state{Ontario}\country{Canada}}
\email{nezzatijivan@brocku.ca}

\setcopyright{none}
\renewcommand\footnotetextcopyrightpermission[1]{}

\begin{document}

\begin{abstract}

Engineers at Ciena diagnose slow and stuck programs from Linux kernel traces. Reading a trace takes expertise, and a trace is far too large and too interleaved for a large language model (LLM) to read: a model that sees only part of it declines to answer or reports a problem that is not there, and a false alarm costs an engineer hours. We present \sysname, an assistant inside Trace Compass in which code measures and the LLM explains. Analyzers compute measured findings from the whole trace; the LLM makes only small decisions that code checks, writes the answer from the findings alone, and opens the Trace Compass views that show the evidence. To measure false alarms as well as answers, we built \bench, a benchmark of nine fault-switch programs whose 56 traces come with answer keys written by the programs themselves, and whose questions are asked of traces with and without each symptom. \sysname's verdicts reach a balanced accuracy of 0.93, stable across three runs, against 0.58--0.69 for baselines in which an LLM reads trace text or TMLL's analyses. A coding agent with the same answering model and a shell over the whole trace finds nearly as many problems (recall 0.91 against 0.93), but raises nearly five times as many false alarms, most of them on the everyday wording of the questions, and takes 13 times as long per answer. 

\end{abstract}


\maketitle

\section{Introduction}
\label{sec:intro}

A kernel trace records what a program and the operating system did during one execution. A tracer such as LTTng~\cite{desnoyers2006lttng} logs every system call, scheduling decision, wake-up and interrupt, with little overhead. When a program is slow or stuck, the trace holds the evidence of why. Engineers at Ciena, who build software for networking systems, record such traces and read them in Trace Compass~\cite{tracecompass} to find out which thread waits on which, and for how long.

Answering even a simple question from a trace is hard, for three reasons. First, it needs \emph{expertise}: the engineer must know what each thread state and system call means, how the scheduler behaves, and which of Trace Compass's views shows what. Doing this by hand takes hours. Second, traces are \emph{large}: 30 seconds of a small program on a desktop yields 1.4--25 million events. Third, a trace is \emph{not linear} like a log. Events of many threads, processes and CPUs are interleaved, and an answer needs them joined: scheduling, system-call and wake-up events must be put together into a coherent timeline for each thread, and then across threads.

Large language models (LLMs) answer questions in plain language, but a trace defeats them on all three counts. It is too \emph{large}: as text, a trace takes about 66 tokens per event, far beyond any context window, and accuracy drops even on long inputs that fit~\cite{liu2024lost}. It is \emph{not linear}: a sample that fits gives the model fragments of many threads, from which it cannot rebuild a thread's timeline or follow which thread woke which. And it needs \emph{expertise} about one execution that appears in no training corpus~\cite{kandpal2023longtail}, so a model that lacks evidence may fill the gap with a plausible claim~\cite{ji2023hallucination}. Retrieval-augmented generation (RAG)~\cite{lewis2020rag} can add documentation, which explains what a \texttt{futex} wait is but not how long a thread waited or which thread woke it.

Existing work covers parts of this problem. TAAF~\cite{ezaz2026taaf} builds a knowledge graph from slices of a trace and lets an LLM reason over it, but it evaluates only questions about slices, and every question has an answer, so it cannot tell when a system reports a problem that is not there. TMLL~\cite{shahedi2025tmll} applies machine learning to Trace Compass's standard analyses, such as CPU and disk usage over time, but it works on system-wide series and does not answer questions about threads and their dependencies. A coding agent with a shell~\cite{codexcli} can compute its own evidence from the whole trace, but it must also decide by itself what that evidence means.

These approaches leave a broader question open: \emph{can an LLM-based assistant, whether a general coding agent or one built around a trace analysis tool, work with data as large and multi-dimensional as a kernel trace, for the tasks engineers perform on it: comprehension, root-cause analysis, dependencies between threads, quantitative analysis and remediation?} And can its answers be trusted, including when the problem it is asked about is not there? Fig.~\ref{fig:scenario} shows what is at stake for one question.

\begin{figure}[t]
\noindent\fbox{\begin{minipage}{0.96\columnwidth}\small
The threads of a server stop making progress. The engineer asks: \emph{``Do two or more threads of batch\_server each hold a lock that another of them needs, so that they stay blocked for good?''}
In Trace Compass, the engineer must find the program's threads among the desktop's, follow their \texttt{futex} waits, and notice two waits that begin 2\,ms apart and never end.
An LLM given an evenly spread 200{,}000-token sample of the trace text answers ``cannot tell''.
A coding agent with the whole trace runs 19 commands over almost four minutes, names the two threads as ``the strongest candidates'', and still answers ``cannot tell''.
\sysname answers ``yes'', as the program's answer key expects, in 11\,s, from a pattern it reports as consistent with a deadlock. It names both threads, reports that their lock waits were still open when the trace ended 18.2\,s later, says that a kernel trace cannot show which thread owns each lock, and points to the Trace Compass views that show the two waits.
\end{minipage}}
\Description{A boxed example: a deadlock question about batch\_server, answered ``cannot tell'' by an LLM given a sample of the trace and by a coding agent, and ``yes'' by TraceAssist, which names both blocked threads.}
\caption{Motivating scenario: one deadlock question, answered by an engineer in Trace Compass, an LLM, a coding agent and \sysname.}
\label{fig:scenario}
\end{figure}

This paper presents \sysname, an assistant that answers natural-language questions about Linux kernel traces. We developed it for Ciena, whose engineers set three requirements. Answers must come from the whole trace, with values an engineer can check. The assistant must not invent problems, since chasing a false alarm costs hours and trust. And every answer must lead back to the evidence in Trace Compass. The kinds of questions it answers are the kinds Ciena's engineers ask. \sysname follows one rule: \emph{code computes every measurement from the trace, and the LLM only makes small decisions that code checks and writes the answer from those facts.} Analyzers built on Trace Compass's kernel models compute \emph{sized findings}, measurements labelled by how much they matter, such as a bottleneck's share of each round or the waits that never ended. Narrow AI skills map the question to its threads and pick the evidence views, and the answer writer may state only what the findings state. Each answer then opens the Trace Compass views that show its evidence.

To measure what matters in practice, a tool must be asked about problems that are absent as well as present. We therefore built \bench: nine C programs whose fault switch injects one of 44 faults or none, 56 traces with answer keys written by the programs themselves, and 56 questions, each in a precise and an everyday wording and asked of traces with and without its symptom. A coding agent with the same answering model and the whole trace finds nearly as many problems as \sysname, but raises 113 false alarms against 24, at thirteen times the median time per answer. Its own answers show why: it almost always measured correctly, and then called a normal-sized effect, or the program's normal design, the problem. Our answer to the broader question is therefore yes, with a condition: on this benchmark, an LLM-based assistant worked across all five kinds of task when expert code computed and sized the evidence and bound the model's judgement.

We answer five research questions. \textbf{RQ1:} How accurately does \sysname answer, compared with the baselines? \emph{Verdicts: 0.93 balanced accuracy, against 0.58--0.79; explanations: fully correct in 23 of 60 sampled answers, against 12.} \textbf{RQ2:} Where does it work, and why? \emph{Across all five kinds of task, through sized findings, visible stuck waits and whole-trace measurement.} \textbf{RQ3:} Why do the other systems raise false alarms or decline to answer? \emph{Text baselines mostly abstain; the agent mostly misjudges normal effects.} \textbf{RQ4:} Where does \sysname fail? \emph{Where a kernel trace does not record the cause, such as lock owners, and on vague wording.} \textbf{RQ5:} How consistent is it, and how long does an answer take? \emph{Verdicts vary on 8\% of answers across runs; a median answer takes 17\,s.}

This paper makes four contributions:
\begin{itemize}
  \item An industrial application of academic trace analysis: \sysname's architecture, which turns Trace Compass's execution graph and critical paths into sized findings and confines the LLM to small, checked decisions, built into Trace Compass as a plug-in and a headless server (Section~\ref{sec:traceassist}).
  \item \bench, an openly released benchmark of fault-switch programs, traces, program-written answer keys and questions with negative controls (Section~\ref{sec:bench}).
  \item An evaluation against four baselines that use the same answering model, including a coding agent, which shows where and why \sysname works and why the other systems raise false alarms or decline to answer (Section~\ref{sec:evaluation}).
  \item Lessons from building an LLM assistant for trace analysis in industry, and the problems that remain open (Section~\ref{sec:discussion}).
\end{itemize}

\textbf{Industrial relevance.} For practitioners, this paper shows how to add a language model to an existing performance tool while keeping its false alarms low, and what a general coding agent does with the same task. For researchers, it releases \bench with every system's answers, so that other trace assistants can be tested against negative controls, and it names the problems a kernel trace leaves open. The design is not specific to Ciena: it runs on any LTTng kernel trace that the open-source Trace Compass opens, which Ciena's engineers already use, within the limits of Section~\ref{sec:open}.

Section~\ref{sec:background} reviews background and related work, Section~\ref{sec:traceassist} describes \sysname, Section~\ref{sec:bench} the benchmark and Section~\ref{sec:evaluation} the evaluation; Section~\ref{sec:discussion} discusses lessons, threats and open problems, and Section~\ref{sec:conclusion} concludes.
\section{Background and Related Work}
\label{sec:background}

\subsection{Kernel Tracing and Trace Compass}

LTTng~\cite{desnoyers2006lttng} records Linux kernel events with low overhead: system call entries and exits, scheduler switches and wake-ups, timers, interrupts, and block-device, network and signal events. Trace Compass~\cite{tracecompass} turns these events into models an engineer can query. Its \emph{state system} holds, over time, each thread's state, its current system call and each CPU's run queue. Its \emph{execution graph} records which thread woke which. The \emph{critical path} of a thread follows this graph backwards through its waits to the work that delayed it~\cite{giraldeau2016wait}. Critical paths also serve latency profiling~\cite{eaton2022cpt,zhang2022crisp}, anomaly detection~\cite{nourollahi2025tracelens} and regression finding~\cite{shahedi2026archetypes}. Engineers read these models in views such as Control Flow, Resources and Critical Path. The headless Trace Compass Trace Server offers the same analyses through the Trace Server Protocol~\cite{tsp}. Using these views well takes the expertise described in Section~\ref{sec:intro}; \sysname aims to supply it.

\subsection{Language Models over Execution Traces}

TAAF~\cite{ezaz2026taaf} answers natural-language questions about LTTng kernel traces. It builds a time-indexed state system and, for each question, a knowledge graph of threads, CPUs and resources over which an LLM reasons. On TraceQA-100, 100 questions about slices of one trace, it improves accuracy by up to 31.2\% over the state system's raw output, most on multi-hop and causal questions. We follow its labels for single- and multi-hub questions. \sysname differs in three ways. Its analyzers compute the measurements an answer needs, such as wait chains, per-round finish times and waits that never end, so the LLM explains results instead of deriving them. It reads whole traces rather than slices. And our benchmark asks each question of traces with and without its symptom, so it measures false alarms as well as answers.

\subsection{Machine Learning for Trace Compass}

TMLL~\cite{shahedi2025tmll}, built with Ericsson, applies anomaly detection, change-point detection, correlation and capacity planning to the Trace Server's analyses, such as CPU, memory and disk usage over time. Its authors report that technical quality alone did not lead practitioners to adopt it; explainable results and expert knowledge built into the interface did. That lesson shapes \sysname, whose answers point to their evidence and whose analyzers carry the expertise. TMLL now also offers a Model Context Protocol (MCP) server~\cite{tmllrepo}, through which an AI assistant can call these analyses as tools. They work on system-wide series; none answers which thread a question concerns, which thread woke which, or how a wait chain runs to its root. \sysname uses TMLL as one source of supporting evidence, adds thread-level modules to it (Section~\ref{sec:traceassist}), and we evaluate an LLM given TMLL's results as a baseline.

\subsection{Computed Evidence with LLM Explanation, and Coding Agents}

Outside kernel tracing, several systems divide the work as \sysname does. RCACopilot~\cite{chen2024rcacopilot} collects diagnostic data for cloud incidents with handlers and has an LLM explain the root cause. Opal~\cite{zaeed2025opal} adds hardware-counter analytics to LLM prompts to optimize GPU kernels. Related work recommends root causes for cloud incidents~\cite{ahmed2023recommending,kumar2026praxium} and explains slow requests from kernel-level executions~\cite{fournier2021cause}. \sysname brings computed evidence to kernel traces, where it must first be derived from millions of interleaved events, and to open questions rather than classification. General coding agents such as Codex~\cite{codexcli} interleave reasoning with tool use~\cite{yao2023react,jimenez2024swebench}. Given a shell, an agent can compute its own evidence from a trace. We evaluate one as a baseline: it shows what an engineer gets today without a trace-specific assistant.
\section{TraceAssist}
\label{sec:traceassist}

\begin{figure*}[t]
\centering
\includegraphics[width=0.9\textwidth]{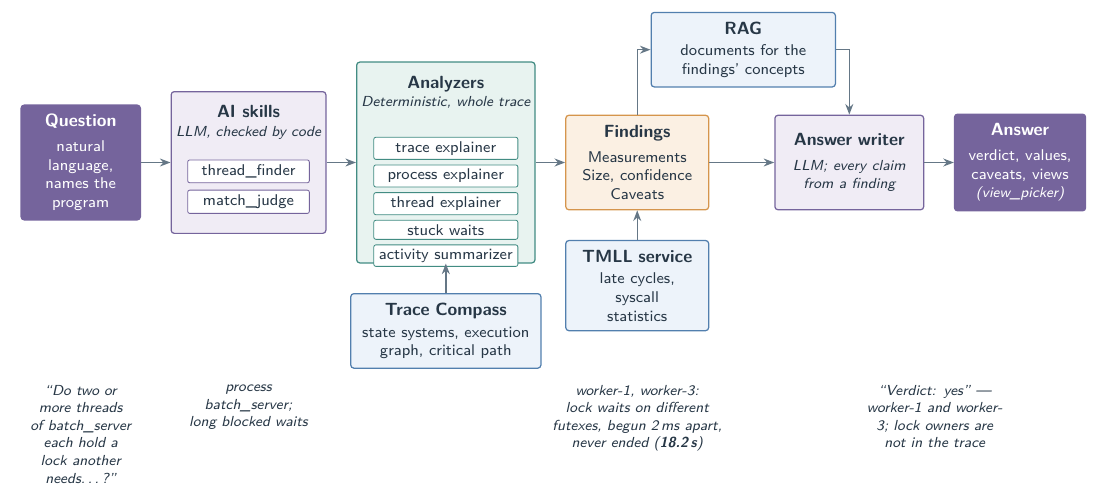}
\Description{Flow diagram: question, AI skills, analyzers over Trace Compass, findings with TMLL and RAG, answer writer, answer; with a deadlock question traced through each step.}
\caption{How one question flows through \sysname, from question to answer. Code computes every measurement from the trace; the LLM makes small, checked decisions (the AI skills) and writes the answer from the findings. The italic text follows the motivating scenario's question, on the trace where two of \texttt{batch\_server}'s workers deadlock, through each step.}
\label{fig:pipeline}
\end{figure*}

\subsection{Problem Setting and Requirements}

A user asks a question $q$ in plain language about a kernel trace $T$ that holds millions of events. The answer starts with a verdict (yes, no, or cannot tell) and explains it with measured values. Ciena's engineers set three requirements. \textbf{R1}: every fact in an answer comes from the whole trace, not from a sample. \textbf{R2}: the assistant does not report a problem that is not there. \textbf{R3}: every answer leads to the evidence in Trace Compass, so that an engineer can check it in a view they already know.

\textbf{Industrial context and status.} Ciena brought the problem, the use case and the kinds of questions its engineers ask about traces. We built \sysname and its benchmark at the university, as a Trace Compass plug-in that Ciena's engineers can run on their own traces. At the time of writing, \sysname has not yet been ported to Ciena's environment; this paper reports its design and its evaluation on \bench, and testing on Ciena's traces is the next step.

\subsection{Architectural Overview}

\begin{figure}[t]
\centering
\includegraphics[width=\columnwidth]{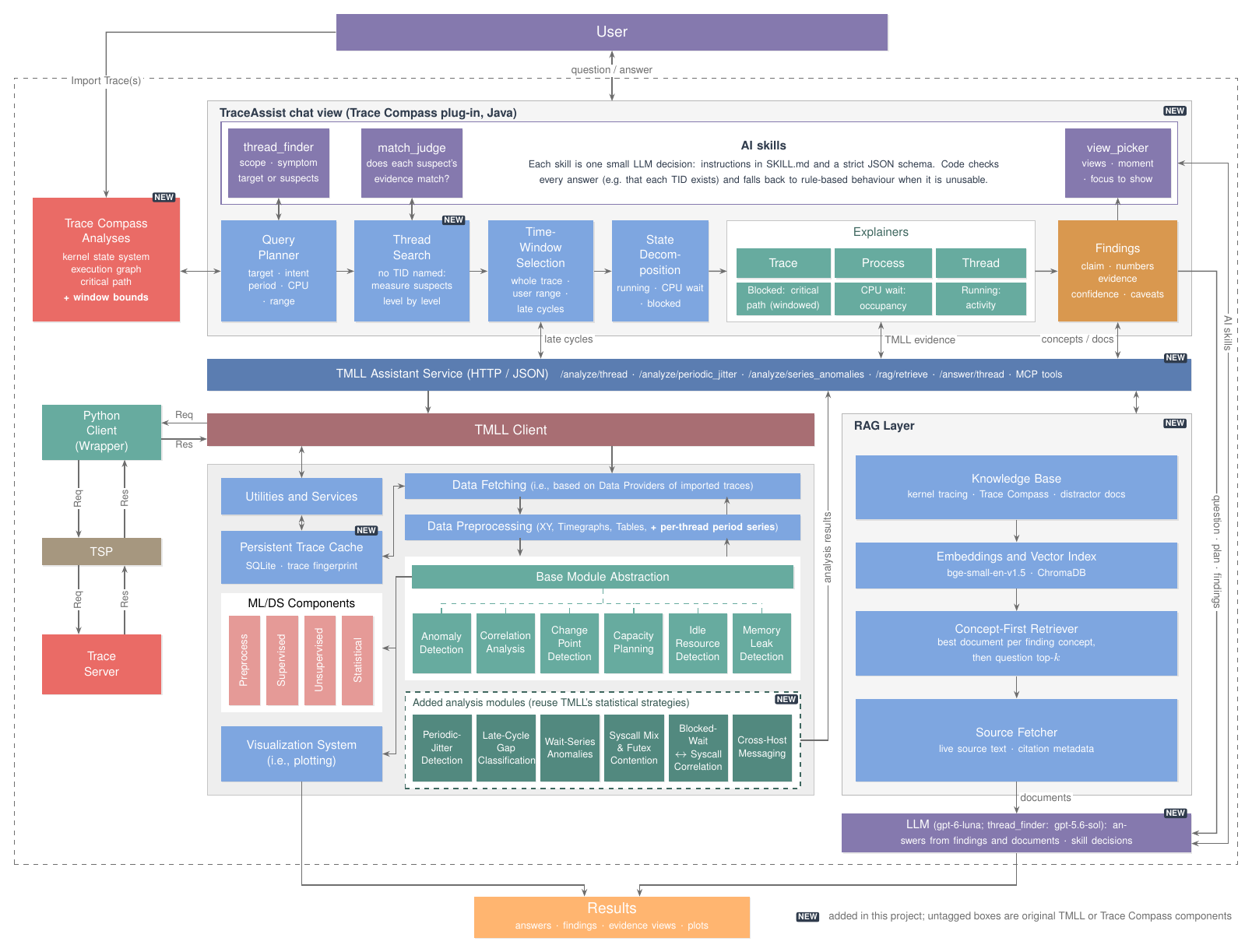}
\Description{Architecture diagram of TraceAssist inside Trace Compass, the TMLL assistant service and client with added analysis modules, the RAG layer and the LLM, with new components marked.}
\caption{What \sysname adds to Trace Compass and TMLL, and where each part runs, drawn on TMLL's architecture figure~\cite{shahedi2025tmll}. Boxes marked NEW were added in this work; the others are TMLL or Trace Compass components. The AI skills (top row) and the answer writer are the only calls to a language model.}
\label{fig:arch}
\end{figure}

\sysname follows one rule: \emph{code computes every measurement from the trace, and the LLM only makes small decisions that code checks and writes the answer from those facts.} The LLM never reads trace events, only 10--30 thousand tokens of computed evidence per question. Fig.~\ref{fig:pipeline} shows how a question flows through three layers:
\begin{align*}
\text{Layer 1:}\quad & (q,\ I(T)) \xrightarrow{\ \phi_1\ } \tau && \text{question to target}\\
\text{Layer 2:}\quad & (T,\ \tau) \xrightarrow{\ \phi_2\ } F && \text{trace to sized findings}\\
\text{Layer 3:}\quad & (q,\ F,\ D) \xrightarrow{\ \phi_3\ } (A,\ V) && \text{findings to answer and views}
\end{align*}
Here $I(T)$ is the inventory of the trace's processes and threads, $\tau$ the target, $F$ the findings, $D$ retrieved documents, $A$ the answer and $V$ the views that show its evidence. $\phi_2$ is deterministic code; $\phi_1$ and $\phi_3$ use the LLM. Table~\ref{tab:capabilities} shows the kinds of question these layers answer, from one thread up to the whole system. Fig.~\ref{fig:arch} shows the static view: what is new and where each part runs. We follow the deadlock question of Fig.~\ref{fig:scenario} through each layer.

\begin{table}[t]
\centering
\caption{What \sysname answers: kinds of question, the depth they reach, and the findings that answer them.}
\label{tab:capabilities}
\footnotesize
\setlength{\tabcolsep}{2.5pt}
\begin{tabularx}{\columnwidth}{@{}>{\raggedright\arraybackslash}p{1.6cm}>{\raggedright\arraybackslash}p{1.2cm}>{\raggedright\arraybackslash}X@{}}
\toprule
Kind & Depth & Findings that answer it (example question) \\
\midrule
Comprehension & Trace, process & Workload, events recorded, threads created and how they ended, signals (\emph{Did anything in jobrunner crash?}) \\
Quantitative & Thread, round & Time by state; late cycles; per-round finish times; delays counted by length (\emph{Did ticker's sampler hiccup once?}) \\
Dependency & Across threads & Who woke whom; wait chain to its root; waits that never end (\emph{Are any threads waiting on each other forever?}) \\
Root cause & Process, system & Bottleneck and its share of each round; who held the CPU; critical path of the longest wait (\emph{Is another program slowing reporter down?}) \\
Remediation & Process & Call counts, sizes and rates per file or socket; rounds without the bottleneck's wait (\emph{Is filestore making thousands of tiny reads?}) \\
\bottomrule
\end{tabularx}
\end{table}

\subsection{Layer 1: From Question to Target}

The first layer decides what a question is about. Users rarely know thread IDs; they ask about a program, a symptom and sometimes a moment. For the deadlock question, this layer picks the \texttt{batch\_server} process as the scope and ``threads blocked for good'' as the symptom.

Understanding the question needs language, so this decision goes to \emph{AI skills}. An AI skill is one narrow decision, defined by an instruction file and a strict JSON schema, whose output code checks before use. \textbf{thread\_finder} reads the question and the inventory $I(T)$. It returns the scope (a thread, a process or the whole trace), the symptom, and either the target or up to five suspects. Every ID it returns must exist in the trace, and a rule-based planner takes over if the call fails. When the target is unclear, a \emph{thread search} measures every suspect one level deeper at a time. After each level, \textbf{match\_judge} rates how well each suspect's evidence matches the question, and code turns the ratings into a pick with a confidence label.

\subsection{Layer 2: From Trace to Sized Findings}

The second layer measures. Deterministic Java analyzers read Trace Compass's state system and execution graph and turn the whole trace into \emph{findings}. For the deadlock question, it finds two worker threads whose lock waits began 2\,ms apart and never ended.

\textbf{Analyzers.} The \emph{trace explainer} summarizes what was recorded and which process is the workload. The \emph{process explainer} splits each thread's time into running, waiting for a CPU and blocked. It follows wake-up edges to find which thread ended each wait, and names the \emph{bottleneck}: the thread the main thread waits on, with its wait chain to the root. The \emph{thread explainer} explains each large share of one thread's time, using the critical path~\cite{giraldeau2016wait} of its longest wait. We added an optional time window to Trace Compass's critical path so that it can cover one wait; this is our only change to Trace Compass.

\textbf{What the models do not keep.} The execution graph records a wait only when the thread is woken, so a thread that is never woken is missing from it. \emph{Stuck-wait detection} reports threads still blocked when the trace ends and classifies their waits; lock-style waits that begin together and never end are reported as \emph{consistent with} a deadlock. The \emph{activity summarizer} reads every event once and records which file, socket or pipe each call used, which threads and processes were created and how they ended, and what each thread's system calls waited on.

\textbf{Findings and sizes.} A finding is a JSON object with a one-sentence claim whose numbers code fills in, the window it covers, the evidence, a confidence level and caveats. Inferences a kernel trace cannot observe directly, such as which thread holds a lock, are marked medium confidence. Findings also carry a \emph{size}. A bottleneck's impact on each round is labelled negligible (under 5\%), minor, or significant (25\% or more). Scheduling delays are counted by length, and call rates are labelled low, moderate or high for their kind. Sizes matter because a healthy program always has a thread that finishes last and a wait that is the longest.

\subsection{Layer 3: From Findings to an Answer}

The third layer writes the answer. For the deadlock question, the answer writer turns the stuck-wait finding into ``yes'', names both threads, and says that a kernel trace cannot show which thread owns each lock.

\textbf{Supporting evidence.} TMLL~\cite{shahedi2025tmll} applies ready-made statistical modules to the Trace Server's system-wide series. We built thread-level modules beside it that reuse its strategies: system-call frequency per thread, late cycles of a periodic thread, a detector that tells a constant slowdown from occasional spikes, and correlation of long waits with overlapping calls. We changed TMLL itself in one place, fixing a z-score preprocessing step that dropped every value tied at the minimum. A local service with a cache keyed by the trace's fingerprint serves these modules to the analyzers. If it fails, \sysname records an ``unavailable'' finding and continues. A small knowledge base of 37 documents on tracing concepts and Trace Compass analyses, including 10 unrelated distractors, adds explanations of the concepts the findings name, retrieved with \texttt{bge-small-en-v1.5} embeddings~\cite{xiao2023cpack}. Documents only explain concepts; every statement about what happened in the trace comes from the findings.

\textbf{Answer writer.} One LLM call writes the answer from the question, the target, the findings and the documents. Its rules require every statement about the trace to come from a finding, with its numbers, and missing evidence to be stated rather than guessed. A question of the form ``is X happening?'' is decided by size: the answer compares the findings' numbers with the question's threshold, uses the sizes the findings carry, and does not count idle waits. The rules also state what is normal for Linux programs in general, such as typical rates of system calls and thread creation. These rules are instructions to the model; apart from reading the verdict line, no code checks the finished answer against the findings. Finally, \textbf{view\_picker} chooses the 1--3 Trace Compass views that show the evidence and the moment to show. The answer writer and two skills use \texttt{gpt-6-luna}. thread\_finder uses the larger \texttt{gpt-5.6-sol}, because choosing the threads a question means is the hardest decision, and the smaller model chose wrong threads too often.

\subsection{Why Not an Agent with Tools?}

An alternative exposes the analyses as tools, for example over MCP, and lets a general agent decide. Such an agent gains the measurements but keeps its judgement free, and the false alarms of the agent we tested came mostly from judgement (Section~\ref{sec:evaluation}). \sysname's fixed, checked steps also make answers fast and repeatable.

\subsection{Integration in Trace Compass}

\begin{figure*}[t]
\centering
\includegraphics[width=0.72\textwidth]{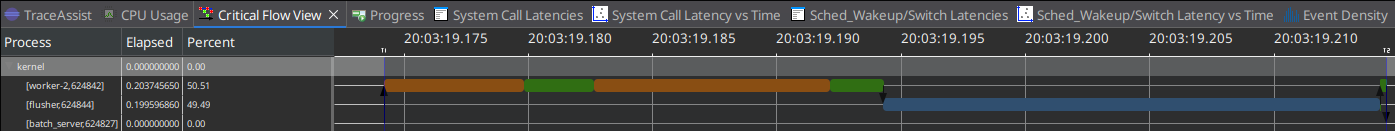}
\Description{Screenshot of Trace Compass's critical path view: worker-2 alternates between waiting for a CPU and running, then flusher sleeps on a timer for about 20 ms before worker-2 finishes.}
\caption{The Critical Path view \sysname opened for \emph{``What is batch\_server's main thread waiting on in each round, and what is holding that up?''}, zoomed to one 40.3\,ms round. \texttt{worker-2} waits for a CPU (orange), runs (green), then waits on \texttt{flusher}, asleep (blue) for 19.9\,ms while holding the lock. The answer's per-round values were within 0.1\,ms of the program's own measurements over all 484 rounds.}
\label{fig:critpath}
\end{figure*}

\sysname is a Trace Compass plug-in. Questions are asked in a chat view next to the trace, and the answer streams into it. Every answer ends with the views that show its evidence, and \sysname opens them, zoomed to the chosen moment, including a critical path computed for the wait in question (Fig.~\ref{fig:critpath}). The engineer checks the claim in a standard view and continues from there. The same code also runs headless in the Trace Compass Trace Server, which the evaluation uses; on 60 test questions, the two chose identical targets and findings. \sysname is about 16{,}600 lines of Java, 3{,}800 lines of Python, three skill files and 13 view descriptions.
\section{\bench: A Benchmark with Negative Controls}
\label{sec:bench}

\subsection{From a Prototype Study to a Benchmark}

An earlier version of \sysname, presented as a non-archival talk at CASCON, was evaluated on one program, \texttt{batch\_server}, with one lock bug, traced for 2, 10 and 30 minutes. On 13 questions in five categories, it answered every question correctly, while the same model given trace slices scored 35\% alone and 68\% with retrieved documents. That study had three limits. Every question had a ``yes'' answer, so it could not show the failure that matters most to Ciena, a problem reported that is not there. \sysname's questions carried thread IDs that the baselines' did not. And the knowledge base held a description of the program that named the cause, so answers could cite it instead of the trace. \bench follows five design rules that remove these limits: \textbf{D1} every question is also asked of traces without its symptom (negative controls); \textbf{D2} no name in a trace or a question reveals the fault; \textbf{D3} the trace is the only evidence, with no program documentation; \textbf{D4} the programs write their own answer keys; \textbf{D5} every question comes in a precise and an everyday wording.

\subsection{Symptoms, Programs and Faults}

We collected 48 performance symptoms of the kinds Ciena's engineers ask about, in seven groups: \emph{timing} (7, e.g., a one-off delay, jitter, tail latency), \emph{waiting} (12, e.g., a bottleneck thread, deadlock, lock contention, priority inversion, waiting on disk or the network), \emph{CPU} (11, e.g., a CPU hog, scheduling delay, load imbalance, interrupt storm), \emph{system calls and I/O} (7, e.g., slow calls, polling, file churn), \emph{lifecycle} (4, e.g., crash, thread churn), \emph{pipelines} (4, e.g., the slowest stage, thundering herd), and \emph{unexpected} behaviour (3). Each has a written criterion for ``present''.

We wrote nine C programs, each one workload with a \texttt{-{}-fault} switch (Table~\ref{tab:programs}); \texttt{-{}-fault none} is the healthy run. The 44 faults and 9 healthy runs make 53 scenarios that cover all 48 symptoms. The faults are real behaviour, not simulated events. The interrupt storm, for example, has a thread issue small direct disk reads from the victim's CPU, and their completion interrupts take about 22\% of that CPU for 12\,s. Thread, process and file names never name the fault, and every trace gets a random name (D2). CPU work is a calibrated arithmetic loop, so a busy thread leaves no misleading system calls. Threads that wake each other share a CPU, which avoids a known misattribution of cross-CPU wake-ups in Trace Compass's critical path. Runs that stay stuck (deadlock, hang, never exits) are ended by a watchdog only after tracing has stopped.

\begin{table}[t]
\centering
\caption{The nine programs of \bench and their faults. Each also has a healthy run.}
\label{tab:programs}
\footnotesize
\setlength{\tabcolsep}{3pt}
\begin{tabularx}{\columnwidth}{@{}>{\raggedright\arraybackslash}p{1.45cm}>{\raggedright\arraybackslash}X@{}}
\toprule
Program & Workload; faults \\
\midrule
\texttt{batch\_server} & Coordinator hands work to 4 workers per round; lock holder sleeps, contention, convoy, deadlock, hang, priority inversion \\
\texttt{ticker} & Sampler that must run every 2\,ms; one-off delay, jitter, gradual slowdown, sudden change, oversleeping, real-time preemption \\
\texttt{crunch} & 8 compute threads meeting at a barrier; load imbalance, barrier straggler, CPU hog, busy-wait, CPU starvation, oversubscription, migrations, odd worker \\
\texttt{filestore} & Record store with writer, reader, stats threads; disk wait, small calls, polling, retry loop, file churn, unexpected scan \\
\texttt{pipeline} & Reader $\rightarrow$ parser $\rightarrow$ 4 sinks over bounded queues; slow stage, bursty input, thundering herd, idle workers, idle thread \\
\texttt{kvstore} & 4 clients and a server process over loopback TCP; slow backend, tail latency, network wait \\
\texttt{cachesvc} & In-memory cache with a loader and 2 servers; memory pressure, allocation churn \\
\texttt{jobrunner} & Dispatcher with a pool of 4 job threads; slow start-up, slow shutdown, crash, fork storm, thread churn, never exits \\
\texttt{reporter} & Renders a report every 50\,ms; noisy neighbour process, interrupt storm \\
\bottomrule
\end{tabularx}
\end{table}

\subsection{Traces and Ground Truth}

Each scenario was recorded for 30\,s with LTTng kernel tracing of the whole machine: scheduling, system calls, timers, interrupts, and network, block-device and signal events. Three scenarios were recorded again \emph{without} the events their symptom depends on (a crash without signal events, a disk wait without block events, a network wait without network events); there, the correct answer is that the trace cannot show it. The 56 traces hold 1.4--25.3 million events each (159 million in all, 5\,GB), with none discarded. Every trace also contains the desktop's own activity, so every question names its program.

Each program writes its own answer key while it runs, through a pipe that the trace cannot record (D4). The key lists the symptoms its fault makes \emph{present}; those arguably present as a side effect, marked \emph{don't care} and not graded; every thread with its ID; when the fault acts; and the program's own measurements, such as round times and lock waits. Every other symptom is \emph{absent}. Vague words need thresholds: a healthy thread is sometimes delayed by a millisecond, and a healthy writer's \texttt{fdatasync} takes 2\,ms. We measured each symptom on every trace of its program and chose thresholds that separate the faults from the healthy runs, such as ``kept waiting to run for 1\,ms or more at least 50 times, or 10\,ms or more once''.

\subsection{Questions and Pairs}

There is one question per symptom and program that can show it: 56 questions. Each has a category (comprehension, root cause, dependency, quantitative, remediation) and a hub scope~\cite{ezaz2026taaf}: \emph{single-hub} questions concern one thread or process, \emph{multi-hub} ones combine evidence across several. Each question has two wordings, both naming the program (D5). The \emph{precise} wording states what counts, with a threshold where the symptom has a size; the \emph{everyday} wording keeps a user's vagueness (Table~\ref{tab:questions}). A remediation question first asks whether the problem exists, so on a trace without it the right answer is that there is nothing to fix. A question names only threads present in every trace of its program.

\begin{table*}[t]
\centering
\caption{One \bench question per category, in its two wordings, with the symptom, program and hub scope it tests.}
\label{tab:questions}
\footnotesize
\setlength{\tabcolsep}{4pt}
\begin{tabularx}{\textwidth}{@{}>{\raggedright\arraybackslash}p{2.1cm}>{\raggedright\arraybackslash}X>{\raggedright\arraybackslash}p{5.2cm}@{}}
\toprule
Category (symptom, program, hub) & Precise wording & Everyday wording \\
\midrule
Comprehension (crash, \texttt{jobrunner}, single) & Does any process of jobrunner die from a signal (such as a segfault or an abort) instead of exiting normally? If so, which process, and which signal? & Did anything in jobrunner crash or get killed? What was it? \\
Root cause (noisy neighbour, \texttt{reporter}, multi) & Does another process compete with reporter for its CPU and slow its work down by 25\% or more? If so, which process, and how much does reporter lose? & Is another program slowing reporter down? Which one, and by how much? \\
Dependency (deadlock, \texttt{batch\_server}, multi) & Do two or more threads of batch\_server each hold a lock that another of them needs, so that they stay blocked for good? If so, which threads? & Are any threads in batch\_server waiting on each other forever? Which ones? \\
Quantitative (one-off delay, \texttt{ticker}, single) & Does any cycle of ticker's sampler thread take far longer than usual (at least 5 times its normal length)? If so, when did it happen, and how late was it? & Did ticker's sampler hiccup once, with one cycle much later than all the others? When, and by how much? \\
Remediation (small calls, \texttt{filestore}, single) & Does filestore make tens of thousands of tiny system calls per second where a few larger ones would do? If so, which calls, and what change would fix it? & Is filestore making thousands of tiny reads or writes? How should it be changed? \\
\bottomrule
\end{tabularx}
\end{table*}

Each question is asked of up to five traces of its program: every trace where its symptom is present or cannot be seen, the healthy run, then the program's other faults, picked at random with a fixed seed (D1). This gives 258 question--trace pairs: 74 present, 178 absent and 6 that the trace cannot show (Table~\ref{tab:composition}); with both wordings, 516 answers per system. Every system receives the same instruction after every question: \emph{``Begin your answer with exactly one line: `Verdict: yes', `Verdict: no', or `Verdict: cannot tell from this trace'. Then answer the question.''} Code reads the verdict, so the counts of true and false positives and negatives need no judge.

\begin{table}[t]
\centering
\caption{Composition of \bench: symptoms and question--trace pairs by symptom group.}
\label{tab:composition}
\footnotesize
\setlength{\tabcolsep}{3.5pt}
\begin{tabular}{@{}lrrrrr@{}}
\toprule
Symptom group & Symptoms & Present & Absent & Cannot see & Pairs \\
\midrule
Timing & 7 & 7 & 24 & 0 & 31 \\
Waiting & 12 & 27 & 49 & 0 & 76 \\
CPU & 11 & 19 & 42 & 2 & 63 \\
System calls and I/O & 7 & 7 & 20 & 3 & 30 \\
Lifecycle & 4 & 4 & 15 & 1 & 20 \\
Pipelines & 4 & 4 & 14 & 0 & 18 \\
Unexpected & 3 & 6 & 14 & 0 & 20 \\
\midrule
All & 48 & 74 & 178 & 6 & 258 \\
\bottomrule
\end{tabular}
\end{table}

\subsection{Schema and Release}

We release \bench openly. One table lists the 258 items, one per question--trace pair, with both wordings, the symptom, its group, category and hub scope, the program, the trace and its fault, and the truth. For present pairs it adds the expected answer: the threads a correct answer names, the cause, the program's own measurements with a tolerance, and for remediation questions the fixes that count. Further tables describe the 48 symptoms, the 53 scenarios and the 56 traces, and a results table holds every system's verdict and answer from Section~\ref{sec:evaluation}. The programs and recording scripts let others regenerate the benchmark on their own machine and kernel: each new recording writes a fresh answer key. The 56 reference traces for the results reported here are archived on Zenodo (see Data availability).
\section{Evaluation}
\label{sec:evaluation}

Our evaluation asks whether an LLM-based assistant can decide, from a kernel trace, whether the symptom a question asks about is present, across the five kinds of task, including when it is absent. We score the verdict that opens each answer, and grade the content of a matched sample of answers against the answer keys. We break this into five research questions:
\textbf{RQ1} How accurately does \sysname answer, compared with the baselines?
\textbf{RQ2} Where does \sysname work, and why?
\textbf{RQ3} Why do the other systems raise false alarms or decline to answer?
\textbf{RQ4} Where does \sysname fail, and what can a kernel trace not show?
\textbf{RQ5} How consistent are \sysname's answers, and how long does an answer take?

\subsection{Setup and Metrics}

\textbf{Baselines.} The four baselines represent what an engineer can use today without \sysname (Table~\ref{tab:baselines}). All use \texttt{gpt-6-luna} at medium reasoning effort, the model of \sysname's answer writer, and all receive the question with the same verdict instruction. Each sees only the trace: no answer key, program log or other system's answers, and every answer comes from a fresh call or session. The text baselines get a 200{,}000-token sample of 20 time-labelled windows spread evenly over the trace, each 0.2--13\,ms long, with a header saying that most events are omitted. RAG adds six documents from \sysname's knowledge base, retrieved with the question alone. LLM + TMLL gets every analysis of a stock Trace Server for the whole trace and the results of TMLL's anomaly-detection and correlation modules, with full detail for the named program. Codex can run any command on the full trace.

\begin{table}[t]
\centering
\caption{The systems compared. All answer with \texttt{gpt-6-luna}; \sysname's thread\_finder uses \texttt{gpt-5.6-sol}.}
\label{tab:baselines}
\footnotesize
\setlength{\tabcolsep}{2.5pt}
\begin{tabularx}{\columnwidth}{@{}>{\raggedright\arraybackslash}p{1.35cm}>{\raggedright\arraybackslash}X>{\raggedright\arraybackslash}p{1.9cm}@{}}
\toprule
System & What the model sees & Limits \\
\midrule
LLM only & Trace text (\texttt{babeltrace2}), sampled & 200k tokens \\
RAG & The same, plus 6 retrieved documents & 200k tokens \\
LLM + TMLL & Standard Trace Server analyses and TMLL results, whole trace & 200k tokens; no follow-up \\
Codex & Shell, \texttt{babeltrace2}, Python; full trace read-only (Codex CLI 0.167.0~\cite{codexcli}) & 4 CPUs, 8\,GB, 30\,min; network to model API only \\
\sysname & Sized findings from the whole trace; documents & About 10--30k tokens \\
\bottomrule
\end{tabularx}
\end{table}

\textbf{Scoring.} On a pair where the symptom is present, ``yes'' is a true positive (TP), and ``no'' or ``cannot tell'' a false negative (FN). On an absent pair, ``yes'' is a false positive (FP), a \emph{false alarm}, and ``no'' or ``cannot tell'' a true negative (TN); we also report how often a system abstains. The 12 answers on pairs the trace cannot show are reported separately. Absent pairs outnumber present ones 2.4 to 1, so plain accuracy would reward always answering ``no''; our main measure is \emph{balanced accuracy}~\cite{brodersen2010balanced}, the mean of recall and specificity. \sysname answered every pair three times with its skill cache off, and the baselines once each; all systems are compared on their first run. \sysname was frozen at one build and knowledge base before these runs, and every saved answer carries their fingerprints.

\begin{table*}[t]
\centering
\caption{Results on \bench's 504 graded answers per system (258 pairs $\times$ 2 wordings, without the 12 the trace cannot show). \sysname: run 1, and mean $\pm$ standard deviation over three runs. Abstain: share of answers that said ``cannot tell''. Time: median wall-clock seconds per answer.}
\label{tab:main}
\small
\begin{tabular}{@{}lrrrrrrrrrrr@{}}
\toprule
System & TP & FN & FP & TN & Precision & Recall & Specificity & $F_1$ & Bal.\ acc. & Abstain & Time (s) \\
\midrule
LLM only & 42 & 106 & 42 & 314 & 0.50 & 0.28 & 0.88 & 0.36 & 0.58 & 72\% & 14 \\
RAG      & 41 & 107 & 40 & 316 & 0.51 & 0.28 & 0.89 & 0.36 & 0.58 & 70\% & 14 \\
LLM + TMLL & 82 & 66 & 62 & 294 & 0.57 & 0.55 & 0.83 & 0.56 & 0.69 & 45\% & 14 \\
Codex    & 134 & 14 & 113 & 243 & 0.54 & 0.91 & 0.68 & 0.68 & 0.79 & 8\% & 219 \\
\midrule
\sysname (run 1) & 137 & 11 & 24 & 332 & 0.85 & 0.93 & 0.93 & 0.89 & \textbf{0.93} & 3\% & 17 \\
\sysname (3 runs) & & & & & .854{\scriptsize$\pm$.007} & .926{\scriptsize$\pm$.007} & .934{\scriptsize$\pm$.003} & .889{\scriptsize$\pm$.007} & \textbf{.930}{\scriptsize$\pm$.005} & & \\
\bottomrule
\end{tabular}
\end{table*}

\subsection{RQ1: Accuracy}

\textbf{\sysname reaches a balanced accuracy of 0.93, and every baseline stays below 0.80} (Table~\ref{tab:main}). It found the symptom in 137 of the 148 answers on present pairs and raised 24 false alarms in 356 answers on absent pairs. Codex, which can compute anything it chooses from the whole trace, reaches 0.79; LLM + TMLL, which sees Trace Compass's standard analyses but nothing computed for the question, reaches 0.69; the two baselines that read trace text reach 0.58. This is the problem of Section~\ref{sec:intro} in numbers: a 200{,}000-token sample covers a few milliseconds of every few seconds, so the text baselines mostly cannot tell. Resampling the 56 questions (cluster bootstrap, 5{,}000 samples) gives 95\% intervals of 0.90--0.96 for \sysname and 0.74--0.84 for Codex; the paired difference (same draws), 0.08--0.19, excludes zero. These intervals are conditional on this benchmark.

\textbf{Content audit: \sysname's explanations are fully correct twice as often as the agent's.} A correct verdict can come with the wrong thread or cause, so we graded the content of a sample of answers against \bench's keys. Before grading, we drew 60 (pair, wording) items from the 148 present answers, stratified by category with half in each wording (fixed seed), and graded the same items for \sysname and Codex, whatever their verdict. Two language-model graders (\texttt{gpt-6-astra} and Claude Opus 5.5) graded every answer, blind to the system, on location (the threads or processes responsible), cause, numbers within the key's tolerance and, for remediation, the fix. A grade is \emph{fully correct} when every applicable field is correct, \emph{partly correct} when the location is correct but the cause, a number or the fix is not, and \emph{wrong} otherwise. The graders agreed on 49 of \sysname's 60 answers ($\kappa$ 0.69) and 53 of Codex's ($\kappa$ 0.81); the authors reviewed the grades and decided the 18 of 120 cases where the graders differed. Table~\ref{tab:audit} shows the result. Both systems usually point at the right place. \sysname's whole answer, however, is fully correct in 23 of 60 items against Codex's 12, and wrong in 5 against 15; on the 15 root-cause items the difference is 7 to 1 fully correct and 0 to 7 wrong. Most answers of both systems are only partly correct, nearly always because the cause is incomplete or a number is missing or off.

\begin{table}[t]
\centering
\caption{Content audit of 60 matched present answers per system, graded against \bench's keys (two blind language-model graders; the authors decided the cases where they differed). Located: answers that both graders, before adjudication, agreed name the responsible threads or processes; it can be lower than Fully + Partly correct, which include the cases the authors decided.}
\label{tab:audit}
\footnotesize
\setlength{\tabcolsep}{4pt}
\begin{tabular}{@{}lrrrr@{}}
\toprule
System & Located & Fully correct & Partly correct & Wrong \\
\midrule
Codex & 45 & 12 & 33 & 15 \\
\sysname & 52 & 23 & 32 & 5 \\
\bottomrule
\end{tabular}
\end{table}

\rqanswer{1}{\sysname's verdicts reach 0.93 balanced accuracy, against 0.58--0.79 for baselines with the same answering model, and in a graded sample its explanations are fully correct in 23 of 60 answers against the agent's 12. The ranking follows how much question-specific evidence each system has.}

\begin{table}[t]
\centering
\caption{Balanced accuracy by symptom group, question category, hub scope and wording (run 1). LLM: LLM only; TMLL: LLM + TMLL.}
\label{tab:breakdown}
\footnotesize
\setlength{\tabcolsep}{3.5pt}
\begin{tabular}{@{}lrrrrrr@{}}
\toprule
 & $n$ & LLM & RAG & TMLL & Codex & \sysname \\
\midrule
Timing           & 62  & .57 & .56 & .64 & .75 & .98 \\
Waiting          & 152 & .56 & .57 & .63 & .77 & .87 \\
CPU              & 122 & .60 & .60 & .85 & .88 & .94 \\
Syscalls and I/O & 54  & .77 & .72 & .53 & .76 & .95 \\
Lifecycle        & 38  & .53 & .63 & .79 & .87 & .90 \\
Pipelines        & 36  & .49 & .43 & .78 & .91 & 1.00 \\
Unexpected       & 40  & .60 & .58 & .58 & .58 & .96 \\
\midrule
Comprehension    & 102 & .57 & .60 & .75 & .82 & .96 \\
Root cause       & 116 & .48 & .52 & .72 & .75 & .94 \\
Dependency       & 96  & .61 & .59 & .59 & .83 & .86 \\
Quantitative     & 126 & .61 & .60 & .71 & .78 & .93 \\
Remediation      & 64  & .73 & .68 & .66 & .85 & .98 \\
\midrule
Single-hub       & 228 & .64 & .62 & .64 & .77 & .92 \\
Multi-hub        & 276 & .52 & .54 & .74 & .81 & .94 \\
\midrule
Precise wording  & 252 & .58 & .56 & .68 & .84 & .96 \\
Everyday wording & 252 & .59 & .60 & .70 & .75 & .90 \\
\bottomrule
\end{tabular}
\end{table}

\subsection{RQ2: Where \sysname Works, and Why}

\textbf{\sysname scores at least 0.86 in every symptom group, category, hub scope and wording} (Table~\ref{tab:breakdown}). It is strongest on timing (0.98), pipelines (1.00) and remediation (0.98), and its multi-hub score (0.94) is as high as its single-hub one, although multi-hub questions need evidence from several threads. Multi-hub questions are harder for the text baselines (0.52 and 0.54, against 0.64 and 0.62 single-hub), as TAAF also found~\cite{ezaz2026taaf}: a few milliseconds of events rarely show a chain of waits. \sysname's answers show the mechanisms behind these results.

\textbf{Sizes turn measurements into verdicts.} On a healthy \texttt{jobrunner} trace, asked whether threads are created ``at a high rate (tens per second or more)'', Codex found five threads created in one burst and answered yes. \sysname found the same five threads, reported ``about 0.17 per second, far below tens per second'', and answered no. On a healthy \texttt{pipeline} trace, asked whether removing one thread's delay would make the program 25\% faster, \sysname named the thread most waited on but reported that Trace Compass's finding labels its impact \emph{minor}, and answered no.

\textbf{Absence of an event is evidence.} On the deadlock trace (Fig.~\ref{fig:scenario}), stuck-wait detection made visible the two waits that never ended, which the execution graph does not record.

\textbf{Whole-trace measurement replaces sampling.} The text baselines see a few milliseconds of every few seconds. \sysname's numbers cover every round: on the lock-holder trace (Fig.~\ref{fig:critpath}) its per-round values were within 0.1\,ms of the program's own measurements over 484 rounds.

\textbf{Question-specific activity fills the gaps of standard analyses.} LLM + TMLL is strong on CPU symptoms (0.85), which its standard analyses cover, and weak on system calls and I/O (0.53), which need the file or call a thread used; \sysname's activity summarizer records that, and scores 0.95.

\rqanswer{2}{\sysname's verdicts hold across all five kinds of task and on multi-hub questions; its answers point to sized findings, visible stuck waits, whole-trace measurement and question-specific activity.}

\subsection{RQ3: Why Other Systems Raise False Alarms or Abstain}

\begin{figure}[t]
\centering
\includegraphics[width=\columnwidth]{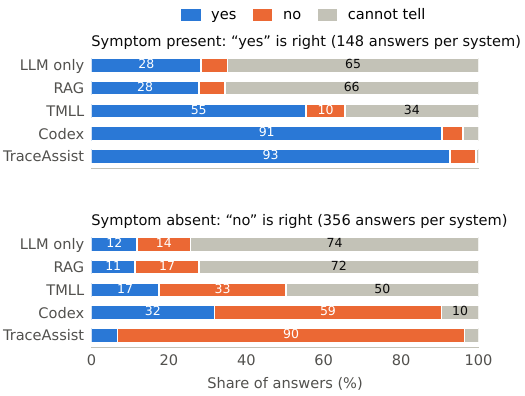}
\Description{Two panels of horizontal stacked bars, one per system, showing the share of yes, no and cannot-tell answers on present and on absent pairs.}
\caption{What each system answered (run 1, both wordings), as a share of its answers on pairs where the symptom is present (top) and absent (bottom).}
\label{fig:verdicts}
\end{figure}

\textbf{The text baselines' specificity is mostly abstention} (Fig.~\ref{fig:verdicts}). LLM only and RAG answered ``cannot tell'' to 72\% and 70\% of questions, which counts as a true negative on an absent pair; when they did answer ``yes'', half their answers were wrong. If only ``no'' counts as correct on absent pairs, balanced accuracy falls to 0.21--0.22 for the text baselines, 0.44 for LLM + TMLL and 0.75 for Codex, but only to 0.91 for \sysname. LLM + TMLL abstained less (45\%) and found more, but raised 62 false alarms, two and a half times as many as \sysname. \sysname abstained on 3\% of answers. On the 12 answers where the trace cannot show the symptom, it answered ``cannot tell'' every time; the baselines did so 10--11 times, mostly as part of their general abstention.

\textbf{Most of Codex's false alarms come from judgement, not measurement.} Codex rarely abstained (8\%) and raised 113 false alarms, nearly five times \sysname's. One author classified each of them from its saved answer after the runs. Only 6 came from measuring the wrong thing or blaming the wrong process. In 54, Codex measured a real effect of normal size, or one below the question's own threshold, and called it the problem; in 40 of all 113, its own answer said the effect was small or brief, and the verdict was still yes. In 32 more, it read the program's design as a fault, such as a reader's pacing sleep or a coordinator waiting for its workers. The remaining 21 matched a real effect of the trace's own fault to a neighbouring symptom (17), or answered an everyday wording that is literally true by design (4). \sysname answered correctly on 97 of these 113; on the same absent answers, only 8 false alarms were \sysname's alone.

\textbf{Vague wording makes false alarms more likely.} Codex said yes on 21\% of absent pairs in the precise wording and on 43\% in the everyday wording; 76 of its 113 false alarms came from the everyday wording. Across the 258 pairs, the baselines' two wordings got different verdicts on 92--102 pairs, and \sysname's on 40.

\rqanswer{3}{Text baselines mostly decline to answer. The agent we tested finds nearly as many problems as \sysname but often turns a normal-sized effect into a ``yes'': finding the evidence was not its main difficulty; judging it was.}

\subsection{RQ4: Where \sysname Fails}

\textbf{\sysname's errors concentrate where a kernel trace shows a problem only indirectly.} Its weakest group is \emph{waiting} (0.87), with 12 of its 24 false alarms and 7 of its 11 misses. A convoy, a lock holder blocking others, and lock contention all appear as futex waits, but the trace does not record which thread owns a lock, so they are inferred from wake-ups, and \sysname confused them on \texttt{batch\_server}'s traces. Half of its false alarms are of this kind, a real effect of the trace's fault matched to a neighbouring symptom. \texttt{kvstore}'s slow backend was missed in both wordings: its clients are woken through loopback networking, so the critical path ends at ``network'' instead of reaching the server process. The everyday wording costs \sysname 0.06 (0.96 to 0.90), and 18 of its 24 false alarms come from it, typically when a vague ``too long'' meets a normal-sized effect.

Section~\ref{sec:open} lists the symptoms that no kernel trace shows directly.

\rqanswer{4}{\sysname's remaining errors come from what a kernel trace does not record, such as lock owners and wake-ups through loopback networking, and from vague wording.}

\subsection{RQ5: Consistency and Time}

\textbf{\sysname's answers are consistent across runs.} Its balanced accuracy over three runs is $0.930 \pm 0.005$, and 474 of 516 answers (92\%) got the same verdict all three times. Correctness was unchanged on 492 answers (468 always correct, 24 always wrong), more than the 474 with unchanged verdicts, because an answer that moves between ``no'' and ``cannot tell'' on an absent pair stays correct. The persistent errors are systematic: 11 are on \texttt{batch\_server}, mostly its lock symptoms confused with one another, 3 are barrier-straggler false alarms on \texttt{crunch}, and the rest include the loopback blind spot.

\textbf{\sysname answers in seconds; the agent takes minutes.} Its median answer took 17\,s on a desktop workstation, and the first question on each trace, which also builds Trace Compass's analyses, 30\,s. Its answer call alone used about 27{,}000 input tokens, against 160{,}000--205{,}000 for the LLM only, RAG and TMLL baselines, which answered in a median of 14\,s. Codex took a median of 219\,s per answer, thirteen times \sysname's. It ran a median of 16 shell commands and read 0.69 million input tokens per answer.

\rqanswer{5}{Verdicts are stable across runs ($0.930 \pm 0.005$; unchanged on 92\% of answers), and a median answer takes 17\,s, against 219\,s for the agent.}
\section{Discussion}
\label{sec:discussion}

\subsection{Lessons Learned}
\label{sec:lessons}

Six lessons came from building \sysname for an industrial user. We group them by who can use them.

\textbf{Trace-tool builders: size every finding.} In a healthy program, some thread always finishes last and some wait is always the longest. A finding that reports these without a size invites the reader, human or model, to call them a problem. Labels such as negligible, minor and significant, and delays counted by length, let an answer weigh the evidence against what the question asks.

\textbf{Trace-tool builders: absence of an event is evidence too.} Analyses built on events miss what never happened, such as a wait that never ends. Reading what each thread is still blocked in at the end of the trace makes hangs and deadlocks visible. A test harness can hide the same evidence: a watchdog that ends a stuck run inside the trace wakes the blocked threads, and the critical path then blames the watchdog.

\textbf{Teams adding LLMs to performance tools: put the model where language is needed.} In \sysname, code makes every measurement, and each LLM call makes one narrow decision whose output code checks. A small model then suffices for most calls: the answer writer and two of the three skills use \texttt{gpt-6-luna}, and only the thread finder needed a larger model. The coding agent we tested found nearly as many problems (recall 0.91 against 0.93), but it had to judge for itself whether what it measured was the problem asked about. \sysname weighs sized findings against the question's threshold and raised a fifth as many false alarms (24 against 113).

\textbf{Engineers asking questions: state what counts.} Vague wording raised false alarms for every system. Codex said ``yes'' on 21\% of absent pairs in the precise wording and on 43\% in the everyday one, and \sysname's balanced accuracy fell from 0.96 to 0.90. A question that states a threshold, such as ``at least five times its normal length'', gets more reliable verdicts.

\textbf{Benchmark designers: measure false alarms, and keep documents out.} A question set whose answers are all ``yes'' cannot show a tool that reports problems that are not there. Negative controls are cheap to build into a test program, and they are the only way to see this failure. Documentation can also leak the answer: in the prototype study, a description of the program named the threads and the lock, and answers cited it instead of the trace.

\textbf{Operators: optional evidence fails silently.} An assistant that still answers when a supporting service fails gives no sign that evidence is missing, unless it records the gap. \sysname records an ``unavailable'' finding, its runner checks the services' health around every answer, and a build fingerprint in every saved answer keeps versions apart.

\subsection{Threats to Validity}
\label{sec:threats}

\textbf{Construct.} Verdicts are read from one line; the content audit covers 60 of 148 present answers per system, graded by two language models with the authors deciding where they differed. Some everyday wordings are broader than their precise twins, and where the trace shows a cause only indirectly, as with lock ownership in a deadlock, the key still expects a committed verdict. \textbf{Internal.} We developed \sysname against \bench, which is therefore not a held-out test set. Its answer writer states what is normal for Linux programs, and its instructions name \texttt{batch\_server}'s threads, which no baseline was told; without \texttt{batch\_server}, its balanced accuracy is 0.94. thread\_finder uses a larger model, and one author classified Codex's false alarms. \textbf{External.} The programs are small, inject one fault each, and ran for 30\,s on one machine; we wrote the questions after the kinds Ciena's engineers ask; all systems used one model family. \textbf{Conclusion.} The baselines ran once, and the 504 answers are not independent cases.

\subsection{Open Problems}
\label{sec:open}

Some symptoms are hard to see in any kernel trace. Memory pressure needs page-fault events our kernel's LTTng lacks, busy-waiting looks like computing, and lock owners are not recorded, which caused most of \sysname's persistent errors. Wake-ups through loopback networking end the critical path at ``network'', and the critical path stops at preemption, so a priority inversion can be reported without naming the real-time thread behind it. \bench places threads that wake each other on one CPU, so cross-CPU wake-ups remain untested. Industrial use adds many hosts, user-space events, thousands of threads, and whether engineers find the explanations complete enough to act on.
\section{Conclusion and Future Work}
\label{sec:conclusion}

\sysname, developed for Ciena, answers natural-language questions about kernel traces by letting Trace Compass compute sized findings from the whole trace and confining the language model to small, checked decisions and to writing the answer. On \bench, which asks every question of traces with and without its symptom, it decided accurately whether a symptom was present on comprehension, root-cause, dependency, quantitative and remediation questions. A coding agent with the same answering model found nearly as many problems but raised nearly five times as many false alarms. In a graded sample, \sysname's explanations were also fully correct twice as often as the agent's, though most were only partly correct. On this evidence, an LLM-based assistant can work with kernel traces when expert code computes the evidence and bounds the model's judgement. Next, we will grade the content of all answers against \bench's keys, give \sysname's findings to an agent as tools and work on the open problems of Section~\ref{sec:open}. We will also test \sysname at Ciena once it is ported there.

\paragraph{Data availability.} Code, programs and raw results: \url{https://github.com/sneh2001patel/traceassist-icpe2027}. Benchmark tables, all answers and our analyses: \url{https://github.com/naser/tracesymptoms}. The 56 traces and the baselines' inputs are archived on Zenodo: \url{https://doi.org/10.5281/zenodo.24489091}. Code is MIT-licensed; data are CC BY 4.0.

\section*{Use of Generative AI}
AI assistants helped write code and edit the text; the authors checked all content and take full responsibility for it.

\begin{acks}
We thank Ciena for its collaboration and Mitacs for its support.
\end{acks}

\bibliographystyle{ACM-Reference-Format}
\bibliography{references2}
\end{document}